\pdfoutput=1
\documentclass[aps,pra,reprint,superscriptaddress,nofootinbib]{revtex4-2}
\usepackage{amsmath,amssymb,bm}
\usepackage{graphicx}
\usepackage{siunitx}
\usepackage{booktabs}
\usepackage{hyperref}
\usepackage{xcolor}
\newcommand{\FW}{\mathrm{FW}}
\newcommand{\SH}{\mathrm{SH}}
\begin{document}

\title{Simultaneous Compensation of Walk-Off and Diffraction Mismatch in Second-Harmonic Generation}

\author{E. Aleksandravicius}
\affiliation{Vilnius University, Faculty of Physics, Laser Research Center, Sauletekio Ave. 10, Vilnius, Lithuania}
\author{G. Kontenis}
\affiliation{Vilnius University, Faculty of Physics, Laser Research Center, Sauletekio Ave. 10, Vilnius, Lithuania}
\author{D. Gailevicius}
\affiliation{Vilnius University, Faculty of Physics, Laser Research Center, Sauletekio Ave. 10, Vilnius, Lithuania}
\author{K. Staliunas}
\affiliation{Vilnius University, Faculty of Physics, Laser Research Center, Sauletekio Ave. 10, Vilnius, Lithuania}
\affiliation{UPC, Departament de Fisica, Rambla Sant Nebridi 22, 08222 Terrassa (Barcelona), Spain}
\affiliation{ICREA, Passeig Lluis Companys 23, 08010 Barcelona, Spain}

\begin{abstract}
Spatial walk-off limits second-harmonic generation (SHG) in birefringent crystals, particularly for narrow beams. We show that a two-dimensional (2D) refractive-index grating couples three spatial components of the second harmonic and modifies its angular dispersion to compensate both walk-off and diffraction mismatch. In the symmetric limit, the middle Bloch branch develops a stationary inflection, leaving a cubic angular phase mismatch and broadening the phase-matching range. A three-mode model explains the mechanism, while full Floquet--Bloch and propagation calculations determine the optimal parameters for BBO. For a 5-mm crystal, the calculated SH enhancement reaches 5.80 relative to an optimized unmodulated crystal, compared with 4.00 for the one-dimensional (1D) grating studied previously~\cite{Aleksandravicius2026}.
\end{abstract}
\maketitle

\section{Introduction}
Efficient second-harmonic generation (SHG) requires phase matching (PM) between the fundamental wave (FW) and the generated second harmonic (SH). In birefringent nonlinear crystals, exact phase matching is normally obtained only for particular propagation directions at a given FW frequency. In the vicinity of the PM direction, the wave-vector mismatch varies approximately linearly with the incidence angle. The different local slopes of the FW-squared and SH dispersion curves correspond to spatial walk-off: the wave-normal and energy-flow directions do not coincide, the FW and SH beams separate during propagation, and the useful nonlinear interaction length is shortened. The limitation is especially severe for narrow beams and strongly birefringent crystals \cite{Volet2021}.

Several strategies address this problem; standard treatments of three-wave coupling and walk-off are given in Refs.~\cite{Boyd2008,Saltiel2005}. Quasi-PM and its engineered variants \cite{Arie2010,HumFejer2007} use a longitudinal modulation of the quadratic susceptibility to compensate phase mismatch \cite{Armstrong1962,Magel1990,Fejer1992,Houe1995}. Walk-off-compensation in principle can be achieved by stacking periodically reversed slices with reversing crystal orientation while preserving birefringent PM \cite{Zondy2003a,Zondy2003b}. The composition grading can optimize nonlinear conversion in the presence of walk-off as well \cite{Huang2007}. A different possibility follows from photonic-crystal engineering: periodic modulation of the \emph{linear} refractive index can reshape spatial dispersion, producing diffraction management, self-collimation, and broad angular transmission windows \cite{Eisenberg1998,Eisenberg2000,Pertsch2002,Christodoulides2003,Garanovich2012,Joannopoulos1995,Notomi2000,Locatelli2005,Staliunas2006,Maigyte2015}. Periodic structures have also been widely used to create additional quadratic PM channels and Bragg-assisted nonlinear interactions \cite{Berger1998,Roppo2008,Nistor2010,Martorell1997,Novikov2016,Lai2023,Ledezma2022}.

\begin{figure*}[t]
\centering
\includegraphics[width=0.8\textwidth]{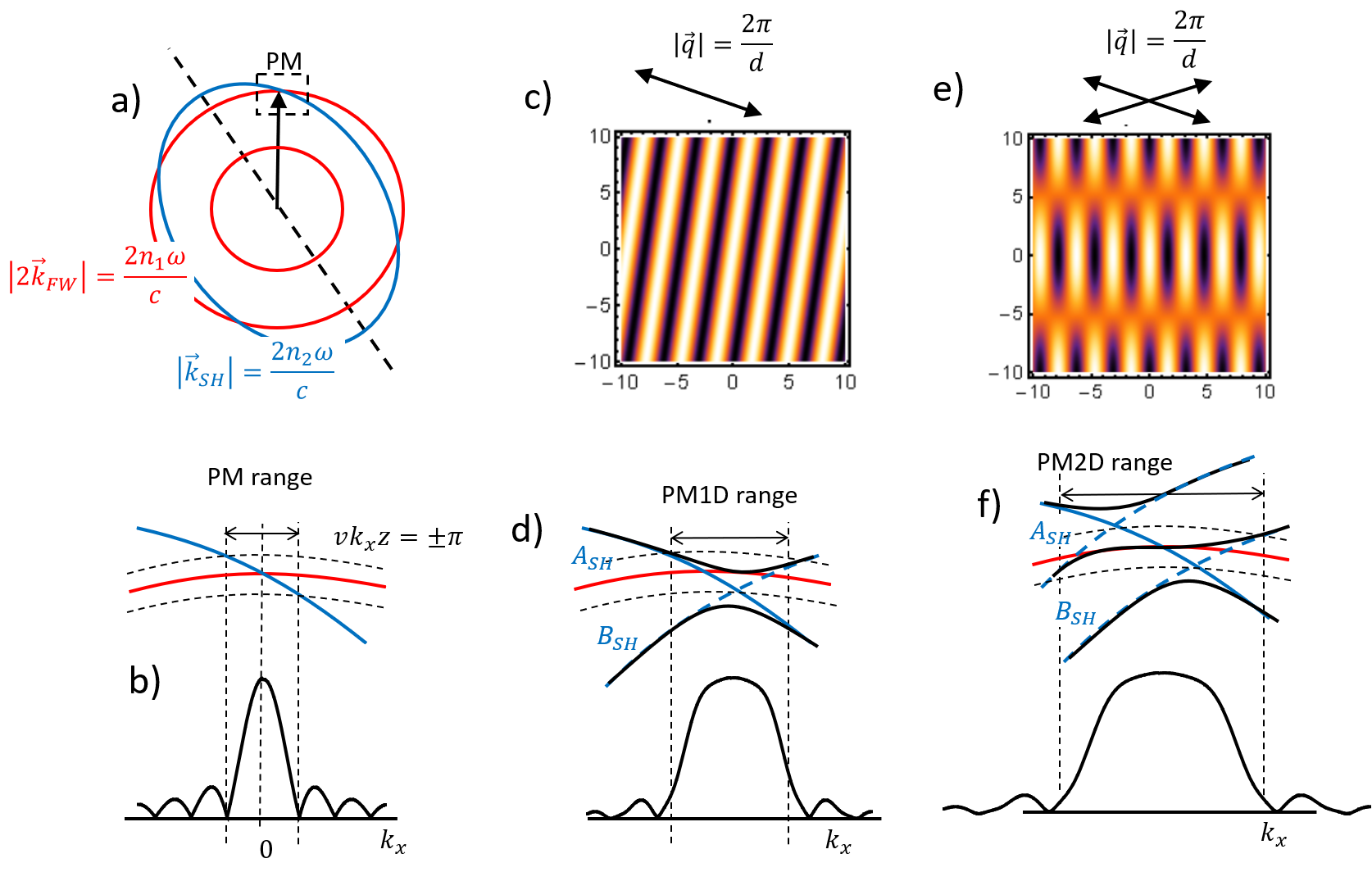}
\caption{(a) Birefringent type-I PM occurs at the intersection of the FW-squared (red) circle and SH (blue) dispersion ellipse. (b) In an unmodulated case the different local slopes produce a narrow PM range (dashed lines) which results in a spatial walk-off. (c),(d) A 1D refractive-index grating creates two Bloch branches of the SH wave whose slope can be matched with the slope of FW-squared, broadening the PM range. (e),(f) The 2D grating creates three branches of the SH wave, where the slope and the curvature of the middle branch can be matched with those of the FW-squared wave. In (e) the grating aligned with the nominal PM direction is shown, but in general it can be tilted. }
\label{fig:concept}
\end{figure*}

In a recent work \cite{Aleksandravicius2026}, a complementary approach was proposed. Rather than employing periodicity to supply a reciprocal-lattice vector,  a wavelength-scale refractive-index grating (a tilted 1D grating) was used to modify the angular dispersion of the SH wave around the PM point. By selecting the grating periodicity and orientation, the local slopes of the SH and FW-squared driving-field dispersions can be matched, broadening the angular PM range (Fig.~\ref{fig:concept}). In the spatial domain this suppresses the effective walk-off. 
Here ``FW-squared'' refers to the nonlinear driving polarization proportional to $A_{\FW}^2$. 

The phase-matching range can be broadened further if the grating matches not only the slopes of the SH and FW-squared dispersion curves, but also their curvatures. The slope mismatch represents the effective transverse walk-off, whereas the curvature mismatch represents different diffraction strengths between the SH field and the FW-squared driving field. We therefore seek to suppress both the walk-off-related and diffraction-related angular mismatch. Whereas a 1D refractive-index grating splits the SH spatial dispersion into two branches [Fig.~\ref{fig:concept}(d)], the two grating components produce three coupled branches [Fig.~\ref{fig:concept}(f)]. The middle SH branch can then be engineered to match both the slope and the curvature of the FW-squared dispersion locally. The 2D geometry provides three useful control parameters---a common transverse wave-vector shift and two longitudinal detunings, equivalently related to the periods and orientation of the two grating components. In the symmetric limit, an explicit stationary-inflection condition follows analytically; more general compensated geometries require solving the two derivative constraints together with the resonance condition.

The three-mode model explains the physical mechanism but does not determine the final grating parameters. Higher diffraction orders, the modulation of the FW, and the exact BBO dispersion shift the optimum. We therefore first study the three-mode response and derive the stationary-inflection condition (Secs.~II--IV). We then use the full propagation model to optimize the grating and evaluate its fabrication constraints (Sec.~V). Section~VI summarizes the physical result and its limitations.

\section{Paraxial three-mode model}
We consider a two-dimensional paraxial model with the transverse coordinate $x$ and longitudinal (propagation) coordinate $z$. The $z$ axis is chosen along the PM direction of the unmodulated crystal. We denote by $A_{\FW}(x,z)$ and $A_{\SH}(x,z)$ the slowly varying envelopes of the FW (frequency $\omega$) and SH (frequency $2\omega$) waves, respectively. We assume continuous-wave excitation, or pulses sufficiently long that temporal walk-off and group-velocity effects can be neglected.

For the type-I interaction considered here, $(o+o\rightarrow e)$, the ordinary FW is taken to propagate without transverse walk-off (dispersion curve is a circle), whereas the extraordinary SH wave experiences walk-off (dispersion curve is an ellipse). The paraxial envelope equations read:
\begin{subequations}\label{eq:sh-fw-system}
\begin{align}
\frac{\partial A_{\SH}}{\partial z}
&=
i d_{\SH}\frac{\partial^2 A_{\SH}}{\partial x^2}
+
v\frac{\partial A_{\SH}}{\partial x}
+i\chi A_{\FW}^2,
\label{eq:sh-fw-system-a}
\\
\frac{\partial A_{\FW}}{\partial z}
&=
i d_{\FW}\frac{\partial^2 A_{\FW}}{\partial x^2}
+i\chi A_{\SH}A_{\FW}^{*}.
\label{eq:sh-fw-system-b}
\end{align}
\end{subequations}
Here $d_j=1/(2k_j)$ are the paraxial diffraction coefficients, where $k_j=n_j\omega_j/c$ are the corresponding propagation constants inside the crystal. The quadratic term in Eq.~(\ref{eq:sh-fw-system-a}) drives SH generation, while the first-order derivative term $v\,\partial_x A_{\SH}$ describes the transverse walk-off of the SH wave. 

In the quasi-analytical study we use the undepleted-pump approximation. We therefore solve the nonlinear evolution of the SH field while retaining only the linear diffractive propagation of the FW and neglecting the back-conversion term in Eq.~(\ref{eq:sh-fw-system-b}). The extraordinary SH dispersion in the transverse Fourier space is $-d k_x^2-vk_x$, where $d\equiv d_{\SH}=1/(2k_{\SH})$ and $v$ is the walk-off slope. Since SHG is driven by $A_{\FW}^2$, the appropriate reference dispersion is that of the FW-squared driving field. If $k_x$ denotes the SH transverse wave number, each FW constituent carries transverse wave number $k_x/2$, and the propagation phase of the FW-squared term is $-z d_{\FW}k_x^2/2$. For a finite pump, this equal-angle assignment is an approximation: in Fourier space the exact source is the convolution
\begin{equation}
\widetilde{A_{\FW}^2}(k_x,z)=\int dp\,\widetilde A_{\FW}(p,z)\widetilde A_{\FW}(k_x-p,z).
\label{eq:convolution}
\end{equation}
The simple reference parabola corresponds to the equal-angle, locally coherent contribution $p=k_x/2$; different pairs of pump components generally accumulate different phases. This limitation is revisited in the full model. At exact type-I PM, $k_{\SH}\simeq 2k_{\FW}$ and therefore $d_{\FW}/2\simeq d_{\SH}\equiv d$. Consequently the leading mismatch close to the PM direction is the linear walk-off term, while a residual curvature mismatch describes different  diffractions.

Next we introduce two Fourier components of the refractive-index modulation. In the coupled mode description they couple the central SH component $A_1$ to two diffracted components $A_2$ and $A_3$. The dispersions of the central component and the two diffracted components are
\begin{subequations}
\begin{align}
 k_1(k_x)&=-vk_x-dk_x^2,\label{eq:k1}\\
 k_2(k_x)&=-v(k_x-q_x)+q_{z1}-d(k_x-q_x)^2,\\
 k_3(k_x)&=-v(k_x-q_x)+q_{z2}-d(k_x-q_x)^2.
 \label{eq:k23}
\end{align}
\end{subequations}
Two diffracted components have the same transverse modulation wavenumber $q_x$ but different longitudinal ones $q_{z1}$ and $q_{z2}$. The modulation-induced coupling is denoted by $m$; for a sinusoidal index perturbation we use
\begin{equation}
 m=\frac{\pi\Delta n}{\lambda_{\FW}},
 \label{eq:m}
\end{equation}
where $\Delta n$ denotes the \emph{peak-to-peak} refractive-index contrast of each sinusoidal grating at the SH frequency. Indeed, $\delta n_{\SH}=(\Delta n/2)\sin(\bm q\cdot\bm r)$ produces a Fourier coupling $(k_{\SH}/n_{\SH})(\Delta n/4)=\pi\Delta n/\lambda_{\FW}$. This convention is used throughout the paper; see also Ref.~\cite{Aleksandravicius2026}.

After subtracting the dispersion of a FW-squared wave $k_0=-dk_x^2$, the three-mode equations become:
\begin{equation}
\frac{d\bm A}{dz}=M\bm A+\bm s,
\qquad
\bm A=(A_1,A_2,A_3)^T,
\label{eq:driven}
\end{equation}
where $\bm s=i\chi A_{\FW}^2(1,0,0)^T$ is the nonlinear drive of the central SH component. For the angle-resolved reduced calculation we treat this source as independent of $z$ in the interaction representation, thereby neglecting changes of the pump's angular convolution during propagation. The coupling matrix is
\begin{equation}
M=i\begin{pmatrix}
 k_1-k_0&m&m\\
 m&k_2-k_0&0\\
 m&0&k_3-k_0
\end{pmatrix}.
\label{eq:M}
\end{equation}
There is no direct $A_2\leftrightarrow A_3$ coupling. The two diffracted waves communicate only through the driven central SH component. For zero initial SH field, the formal solution is
\begin{equation}
\bm A(z)=\int_0^z e^{M(z-z')}\bm s\,dz'.
\label{eq:formal}
\end{equation}
We evaluate this expression using an augmented matrix exponential, without introducing $M^{-1}$. The result remains regular when an eigenvalue of $M$ vanishes.

\section{Quasi-analytical results for BBO}
First we evaluate Eqs.~(\ref{eq:k1})--(\ref{eq:M}) using parameters representative of the BBO configuration of Ref.~\cite{Aleksandravicius2026}: $\lambda_{\FW}=1.064~\mu$m, $n=1.6551$, and $v=0.0557$. The transverse Fourier variable used in the calculations is related to the incidence angle $\theta$ by $k_x=4\pi n\theta/\lambda_{\FW}$. Unless stated otherwise, $q_x=2.18~\mu\mathrm m^{-1}$ and $\Delta n=0.0068$. The nonlinear source is weighted by a Gaussian angular spectrum. For these parameters, $d=\lambda_{\FW}/(8\pi n)=0.02558~\mu\mathrm m$, so that $dq_x=0.05576\simeq v$. The coupling $m=\pi\Delta n/\lambda_{\FW}=0.02008~\mu\mathrm m^{-1}$ predicts an ideal symmetric detuning $q=\sqrt{2}m=0.0284~\mu\mathrm m^{-1}$, close to the representative pair $(q_{z1},q_{z2})=(0.03,-0.03)~\mu\mathrm m^{-1}$. The bare shifted-branch crossing offset $dq_x^2-vq_x$ is small but nonzero and must be retained in quantitative comparisons.

\begin{figure*}[t]
\centering
\includegraphics[width=0.85\textwidth]{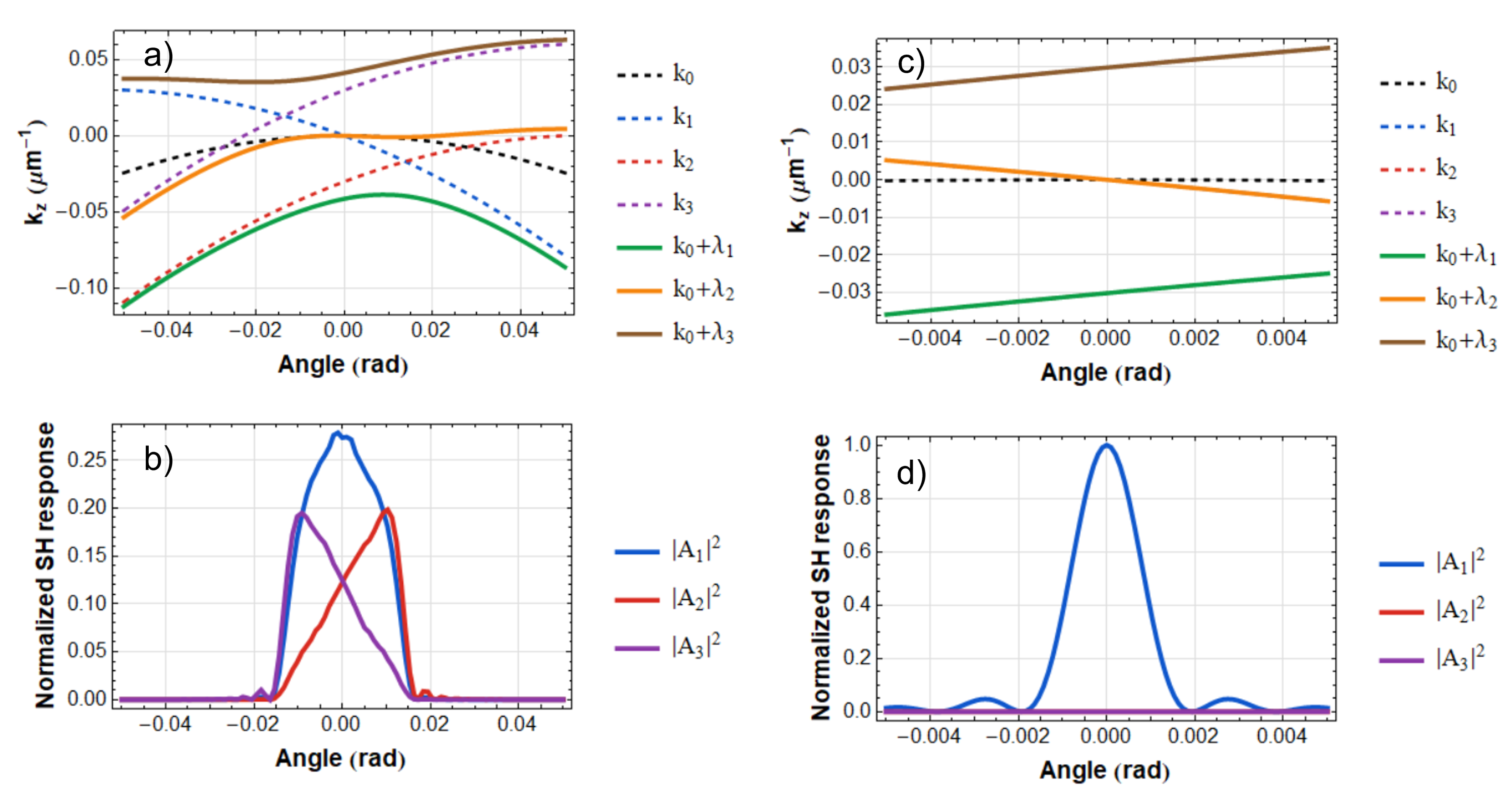}
\caption{Angular dispersion and SH response in the three-mode model. (a) Uncoupled branches (dashed) and hybridized branches (solid) for a 2D grating. (b) Corresponding SH responses of the three coupled components. (c),(d) Unmodulated reference, showing a narrower response around the phase-matching direction; note the different angular scales. Parameters: $\Delta n=0.0068$, $n=1.6551$, $\lambda_{\FW}=1.064~\mu$m, $v=0.0557$, $q_x=2.18~\mu\mathrm m^{-1}$, $q_{z1}=0.03~\mu\mathrm m^{-1}$, and $q_{z2}=-0.03~\mu\mathrm m^{-1}$.}
\label{fig:dispersion}
\end{figure*}

Figure~\ref{fig:dispersion} compares the 2D grating with the unmodulated crystal. Coupling the central SH wave to two diffracted components changes the angular dispersion and broadens the driven response. The generated SH is distributed among $A_1$, $A_2$, and $A_3$. 

\begin{figure*}[t]
\centering
\includegraphics[width=0.7\textwidth]{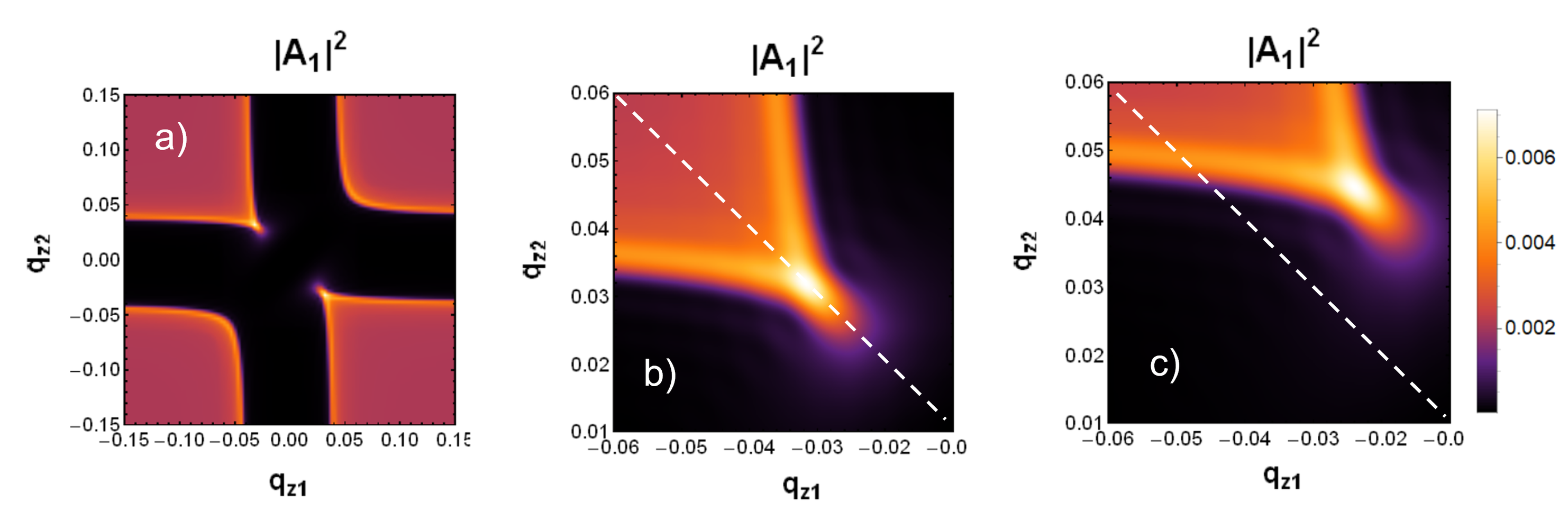}
\caption{Calculated central SH response $|A_1|^2$ versus the two longitudinal grating wave numbers. (a) Full map for $q_x=2.18~\mu\mathrm m^{-1}$. (b) Enlarged region showing a localized maximum near $q_{z1}\simeq-q_{z2}$. (c) For $q_x=2.35~\mu\mathrm m^{-1}$, the maximum shifts away from this symmetry line. Dashed lines mark $q_{z1}=-q_{z2}$. Other parameters are $n=1.6551$, $\lambda_{\FW}=1.064~\mu$m, $\Delta n=0.0068$, and $v=0.0557$.}
\label{fig:maps}
\end{figure*}

The additional degree of freedom introduced by the second grating is most clearly visible by scanning the two longitudinal detunings. We define the angle-integrated central-component response
\begin{equation}
E_1(q_{z1},q_{z2})=\int |A_1(\theta,z)|^2G(\theta)\,d\theta,
\label{eq:E1}
\end{equation}
where $G(\theta)$ is the Gaussian source weight. The total SH response is defined analogously by replacing $|A_1|^2$ with $|A_1|^2+|A_2|^2+|A_3|^2$.

Figure~\ref{fig:maps}(a) shows a characteristic four-arm structure. Each nearly vertical or horizontal feature is associated primarily with bringing one shifted branch into resonance with the central branch; their intersections are the genuinely three-mode regions. The magnified map in Fig.~\ref{fig:maps}(b) reveals that the strongest response occurs near the crossing of the two single-grating resonance conditions. This is consistent with the stationary-inflection picture: optimal performance requires both resonance and the correct hybridization strength to flatten the selected eigenbranch. 

The stationary-inflection condition concerns a hybridized eigenvalue, whereas the measured SH spectrum is a driven response. It additionally depends on eigenvector overlap with the directly driven component, the angular pump distribution, propagation distance, and collection of satellite orders. Thus the maximum of the finite-length response map need not coincide exactly with the ideal flattening point. The maps in Fig.~\ref{fig:maps} use a fixed transverse grating wave number $q_x$. The particularly transparent symmetric normal form derived below is obtained for $dq_x=v$, for which the two diffracted branches have slopes opposite to that of the central branch after subtraction of the FW-squared dispersion. Away from this condition, a candidate simultaneous-compensation point must satisfy $\partial_{k_x}\lambda=\partial_{k_x}^2\lambda=0$ for a selected relative-dispersion eigenvalue, in addition to the desired phase-matching offset. Existence and accessibility of such points outside the symmetric subspace are not established by the present analytical solution; the finite-distance optimum need not lie on $q_{z1}=-q_{z2}$. 

Finally we calculate the accumulated conversion depending on the propagation distance. For each $z$ we integrate over the angular source distribution,
\begin{equation}
E_{\rm tot}(z)=\int G(\theta)
\sum_{j=1}^{3}|A_j(\theta,z)|^2\,d\theta.
\label{eq:Etot}
\end{equation}
The plotted quantity is an angle-integrated generated SH signal. In particular, its absolute magnitude depends on the drive amplitude, angular integration convention, and interaction length. The central order $E_1$ and the sum over all three orders $E_{\rm tot}$ also represent different collection geometries; the latter is an appropriate total-power when the diffracted orders are collected.

The response maps in Fig.~\ref{fig:maps} illustrate the enhancement near the coupled-mode resonances. For the illustrated propagation distance of $z=3$~mm, the reduced model indicates an increase in the generated SH signal by roughly a factor of two for a 1D grating and three for a 2D grating, relative to the off-resonant background. These values are qualitative estimates from the displayed maps, not the optimized total-power enhancement factors. The quantitative full-model comparison is presented in Sec.~V.

\section{Dispersion inflection normal form}
For the analytical estimates we consider the maximally symmetric situation $d q_x=v$ and $q_{z1}=q$, $q_{z2}=-q$. In this case the factorized modulation pattern is aligned with the $x$ and $z$ axes, which means that the two shifted SH dispersion branches cross the nominal PM axis $k_x=0$ symmetrically at $k_z=\pm q$, as sketched in Fig.~\ref{fig:concept}(e,f). After subtracting the dispersion of the FW-squared term $k_0=-dk_x^2$, the central branch has slope $-v$, whereas the two branches of diffracted waves have slopes $-v+2dq_x=+v$. Then the three-mode problem reduces to
\begin{equation}
H=\begin{pmatrix}
-vk_x&m&m\\
m&vk_x+q&0\\
m&0&vk_x-q
\end{pmatrix}.
\label{eq:Hnormal}
\end{equation}

The characteristic polynomial of Eq.~(\ref{eq:Hnormal}) is
\begin{multline}
F(\lambda,k_x)=(-v k_x-\lambda)
[(v k_x-\lambda)^2-q^2]\\
-2m^2(v k_x-\lambda).
\label{eq:char}
\end{multline}
Because $F(-\lambda,-k_x)=-F(\lambda,k_x)$, the eigenvalue of the middle branch that crosses the origin is an odd function of $k_x$ and can be expanded as
\begin{equation}
\lambda_0(k_x)=c_1k_x+c_3k_x^3+O(k_x^5).
\end{equation}
Substitution into Eq.~(\ref{eq:char}) gives
\begin{equation}
c_1=\frac{2v m^2-vq^2}{q^2+2m^2},\qquad
c_3=\frac{(v-c_1)^2(v+c_1)}{q^2+2m^2}.
\label{eq:c1c3}
\end{equation}
The linear term, which represents the residual first-order angular mismatch and hence the effective walk-off, vanishes at
${q^2=2m^2}$.
At this condition the middle branch has a stationary inflection,
\begin{equation}
\lambda_0(k_x)=\gamma k_x^3+O(k_x^5),\qquad
\gamma=\frac{v^3}{4m^2}.
\label{eq:cubic}
\end{equation}
The antisymmetric detuning makes the middle branch odd and therefore removes its quadratic term by symmetry, while the ratio between detuning $q$ and coupling $m$ is then used to cancel the remaining linear term. In this sense the two-grating geometry supplies the additional degree of freedom required to suppress both the first- and second-order angular mismatch.

The cubic normal form also illustrates the asymptotic bandwidth advantage. For an ordinary linear mismatch the characteristic coherent angular width scales as $\Delta k_x\propto z^{-1}$, whereas for the cubic mismatch of Eq.~(\ref{eq:cubic}) it decreases only as $\Delta k_x\propto z^{-1/3}$. For a sufficiently broad source spectrum this implies asymptotic integrated responses $E_0\propto z$ and $E_{\rm cub}\propto z^{5/3}$. These exponents follow from a single locally dominant, efficiently driven branch with approximately constant source spectral density and no pump depletion. They are asymptotic predictions of the ideal normal form, not fitted exponents for the finite-distance calculations in Sec.~III; the calculations in Sec.~III use the complete parabolic dispersions and a finite angular source spectrum.

\section{Full-lattice calculations and fabrication-oriented optimization}
The three-mode model neglects several effects present in the modulated crystal. We therefore use a spatially resolved  model in which the refractive-index modulation acts directly on both interacting fields, all diffraction orders generated by the lattice are retained automatically, and pump depletion is included. The two-component grating is represented by
\begin{equation}
m_j(x,z)=m_{j1}\cos(q_xx-q_{z1}z)
          +m_{j2}\cos(q_xx-q_{z2}z),
\label{eq:micro-mod}
\end{equation}
where  $j\in\{\FW,\SH\}$ and $m_{j1}$ and $m_{j2}$ are the modulation amplitudes at the corresponding optical frequency. For two equal index gratings, $m_{j1}=m_{j2}\equiv m_j$. For the SH modulation $m_{\SH,l}=(k_{\SH}/n_{\SH})(\Delta n/2)$, the magnitude of each resonant Fourier matrix element is $m_{\SH,l}/2=m$ in Eqs.~(\ref{eq:M}) and (\ref{eq:Hnormal}). The FW modulation strength need not be equal because the refractive-index response can be frequency dependent.

The full propagation equations are
\begin{subequations}\label{eq:micro-system}
\begin{align}
\frac{\partial \widetilde A_{\SH}(k_{x},z)}{\partial z}
&=i k_{z,\SH}(k_{x}) \widetilde A_{\SH}(k_{x},z)
\nonumber\\[-2pt]
&\quad+i \mathcal F_{x} [m_{\SH}(x,z)A_{\SH}]
\nonumber\\[-2pt]
&\quad+i \chi \mathcal F_{x} [A_{\FW}^{2}(x,z)],
\label{eq:micro-sh}\\
\frac{\partial \widetilde A_{\FW}(k_{x},z)}{\partial z}
&=i k_{z,\FW}(k_{x}) \widetilde A_{\FW}(k_{x},z)
\nonumber\\[-2pt]
&\quad+i \mathcal F_{x} [m_{\FW}(x,z)A_{\FW}]
\nonumber\\[-2pt]
&\quad+i \chi \mathcal F_{x} [A_{\SH}(x,z) A_{\FW}(x,z)^{*}].
\label{eq:micro-fw}
\end{align}
\end{subequations}

\begin{figure*}[t]
\centering
\includegraphics[width=0.80\textwidth]{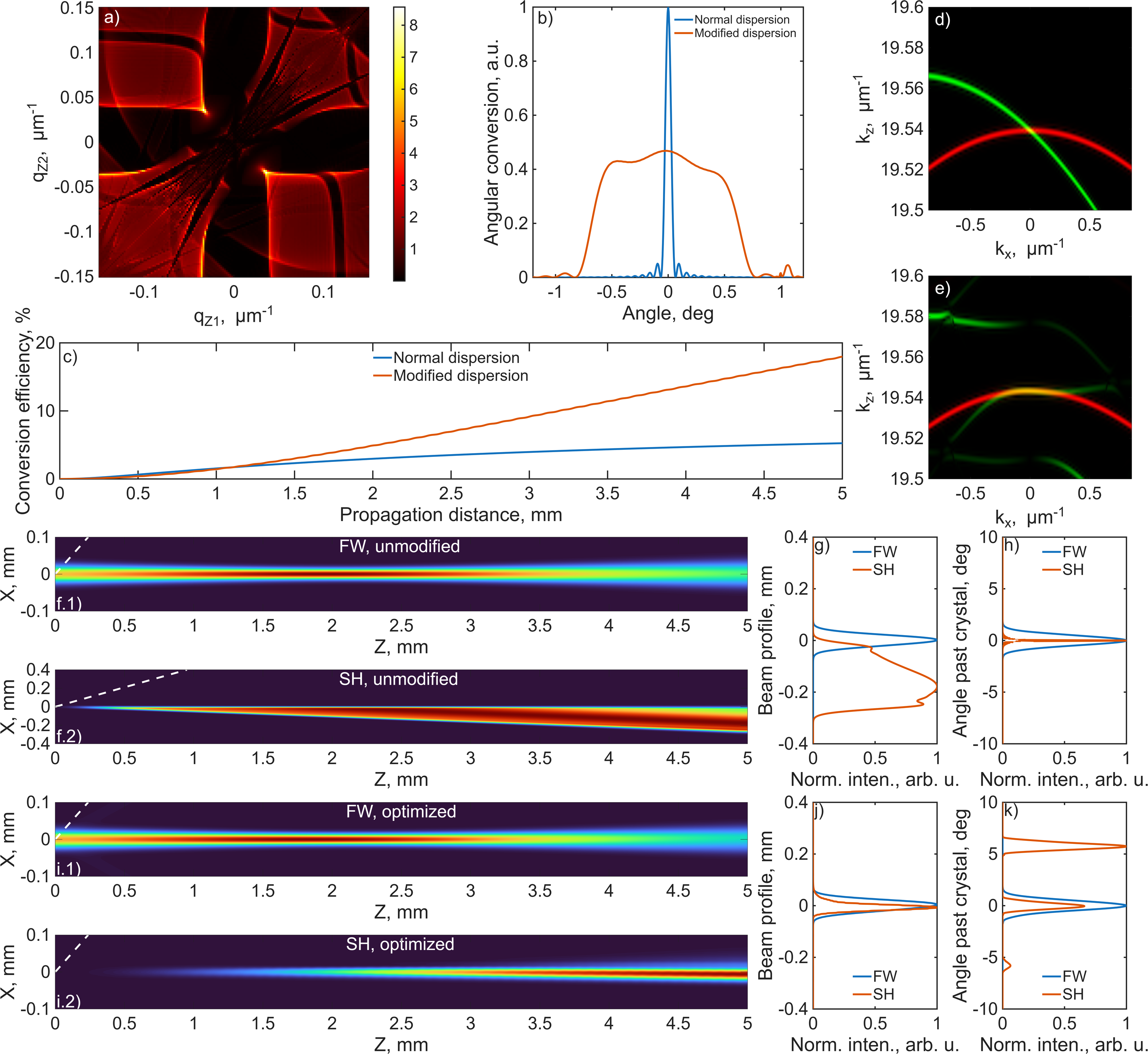}
\caption{Spatially resolved simulation results for the 2D-grating structure. (a) Total SH using uniform angular illumination (between -2 and 2 degrees) relative to the unmodulated crystal for exact dispersion surfaces at $q_{x}=1.967~\mu\mathrm m^{-1}$; (b) angular response of the modified and unmodified systems at $q_{x}=1.967~\mu\mathrm m^{-1}$, $q_{z1}=-0.0325~\mu\mathrm m^{-1}$ and $q_{z2}=0.0345~\mu\mathrm m^{-1}$; (c) propagation-dependent conversion for the cases shown in (b) for a Gaussian beam with an $e^{-2}$ intensity radius of 17.7~$\mu$m and a waist at 2 mm; (d) and (e) dispersion curves for the cases shown in (b); (f.1-2) and (i.1-2) input FW Gaussian beam and generated SH intensity distributions as it propagates for the unmodified and optimized 2D grating cases, respectively, dashed white line indicates optical axis; (g) and (j) beam profiles at the crystal exit interface; (h) and (k) beam far-field profiles. Other parameters are: $n=1.6544$, $\lambda_{\FW}=1.064~\mu$m,  $\Delta n=0.0068$.}
\label{fig:micro1}
\end{figure*}

For a small refractive-index perturbation $\delta n_j(x,z)$, the paraxial modulation potential entering Eq.~(\ref{eq:micro-system}) is, to first order,
\begin{equation}
m_j(x,z)=\frac{k_j}{n_j}\,\delta n_j(x,z),
\label{eq:mj-index}
\end{equation}
with $k_j=n_j\omega_j/c$. Here $\delta n_j$ denotes the local index deviation from the unmodulated value. If the experimentally quoted modulation depth $\Delta n$ is defined as the peak-to-peak index contrast, $\delta n=(\Delta n/2)\sin(\bm q\!\cdot\!\bm r)$; the resonant Fourier matrix element then contains the additional factor $1/2$. With this convention the reduced coupling used above is $m=\pi\Delta n/\lambda_{\FW}$. Thus the same physical index pattern generally acts with different strengths on FW and SH, and the definition of $\Delta n$ must be kept fixed when comparing the microscopic and coupled-mode descriptions.

A direct check of the spatially resolved model is obtained by setting $\chi=0$ and launching a narrow probe. Fourier analysis of the propagated field then reconstructs the Bloch dispersions produced by the two gratings. Restoring $\chi$ allows the calculation to determine the angular SH spectrum, real-space walk-off, pump depletion, and integrated conversion. This tests whether the broad phase-matching region predicted by the three-mode model remains when the higher diffraction orders and FW modulation are included.

The maps in Figs.~\ref{fig:maps}(a) and \ref{fig:micro1}(a) show related resonance structures, but should not be compared quantitatively as the dispersion curves and parameters are not the same, notably $q_{x} = 1.967~\mu\mathrm m^{-1}$ to maintain exact inflection for this dispersion. The comparison to the three-mode model identifies additional narrow diagonal resonances in the full lattice, arising from higher-order combinations $n_1q_{z1}+n_2q_{z2}$.

\begin{table*}[t]
\caption{Full-model BBO design results for $w=17.7~\mu$m and $L=5$~mm. The enhancement is total generated SH relative to the optimized unmodulated crystal, not an absolute efficiency. Values are obtained from the full-lattice numerical study.}
\label{tab:design}
\begin{ruledtabular}
\begin{tabular}{lcccccc}
Design & $q_x$ ($\mu$m$^{-1}$) & $q_{z1}$ ($\mu$m$^{-1}$) & $q_{z2}$ ($\mu$m$^{-1}$) & Tilt (deg) & $\Lambda_x$ ($\mu$m) & SH enhancement\\
2D grating, unconstrained & 4.141 & +0.2029 & +0.3189 & +0.003 & 1.52 & 5.80\\
2D grating, $\Lambda_x\geq2.0~\mu$m & 3.141 & +0.0594 & +0.1559 & $-0.016$ & 2.00 & 5.41\\
2D grating, $\Lambda_x\geq2.5~\mu$m & 2.513 & +0.0008 & +0.0828 & $-0.040$ & 2.50 & 4.82\\
2D grating, exact inflection & 1.967 & $-0.0325$ & +0.0345 & $-0.010$ & 3.20 & 3.41\\
1D grating, power optimized & 2.136 & +0.0032 & --- & $-0.961$ & 2.94 & 3.99
\end{tabular}
\end{ruledtabular}
\end{table*}

\subsection{Full-model parameters}
The three-mode model shows how the grating can compensate both walk-off and diffraction mismatch, but includes only the central SH wave and two diffracted components. The full calculation includes higher diffraction orders, modulation of the fundamental wave, and the exact extraordinary-wave dispersion of BBO. These additional couplings and the exact BBO dispersion shift the optimum relative to the three-mode prediction. Thus the three-mode model explains why the phase-matching range can be broadened, while the full calculation is needed to determine the grating parameters.

The numerical study considers type-I BBO SHG at $1064\to532$~nm, with an extraordinary-wave phase-matching angle of $22.803^\circ$, and $\Delta n=6.8\times10^{-3}$ peak-to-peak. The reference calculation uses a Gaussian FW beam of $1/e^2$ intensity radius $w=17.7~\mu$m, crystal length $L=5$~mm, and $d_{\mathrm{eff}}=2$~pm/V. The complete calculation propagates both FW and SH, accounts for all lattice diffraction orders, and uses an energy-conserving nonlinear step.

\subsection{Stationary inflection versus maximum generated power}
An exact stationary inflection of the selected relative-dispersion branch requires its offset, slope, and curvature to vanish simultaneously. For the present BBO configuration, the corresponding grating parameters are given in Table~\ref{tab:design} (row ``2D grating, exact inflection'').
The small detuning asymmetry compensates the curvature of the extraordinary-wave dispersion. This exact-inflection design produces a reported total-SH enhancement of 3.41 relative to the tilt-optimized unmodulated crystal, compared with 3.21 for the corresponding optimized one-grating band-shape design. Thus a perfectly flat local dispersion is not necessarily the condition for maximum SH generation in a finite crystal.

Direct optimization of total SH power moves away from the exact stationary-inflection point. The diffracted SH components can then carry transverse energy flow opposite to the original walk-off direction. Several nearly phase-matched angular components may contribute to the generated SH power. For $w=17.7~\mu$m and $L=5$~mm, the full-model optimization yields 5.8 times the unmodulated total SH for two gratings, compared with approximately 4 for the best one-grating design.

The transverse grating period is $\Lambda_x=2\pi/q_x$. Restricting the minimum period sacrifices some ideal conversion but offers a more accessible fabrication geometry. Table~\ref{tab:design} summarizes the results for different periods.

For a 2.0-$\mu$m transverse period, the predicted SH enhancement is 5.41 relative to the optimized unmodulated crystal, or approximately 1.36 relative to the optimized 1D grating. This gives a concrete fabrication target. Femtosecond-written depressed-cladding waveguides in $\beta$-BBO have shown effective index contrasts of $5.3$--$6.8\times10^{-3}$, estimated from their guiding properties~\cite{Li2017BBO}. These values indicate the scale of achievable index changes, but do not establish that a low-scattering 2D sinusoidal modulation of the same amplitude can be fabricated. The attainable geometry, scattering losses, and possible modification of $\chi^{(2)}$ must be measured before the predicted enhancement can be tested.

\section{Discussion and conclusions}
A refractive-index grating with two longitudinal components couples the directly generated SH wave to two diffracted waves. The three-mode model shows that the middle Bloch branch can be made locally parallel to the FW-squared driving dispersion, with the same curvature. The remaining mismatch then starts with a cubic term. This is the main physical result of Secs.~II--IV: by controlling the coupling between three SH waves, we can suppress both the walk-off and diffraction contributions to the angular phase mismatch.

The full calculation shows that higher diffraction orders and the exact extraordinary-wave dispersion shift the optimum. It also shows that maximum SH generation in a finite crystal need not occur at an exact stationary inflection. The optimized 2D grating performs better than an independently optimized 1D grating. For a 17.7-$\mu$m beam and a 5-mm crystal, the reported two-grating enhancement is 5.80 relative to the unmodulated crystal versus approximately 4.00 for one grating. A 2.0-$\mu$m-period constrained two-grating design retains a 5.41 enhancement, with the explicit wave-vector components given in Table~\ref{tab:design}.

The second grating component provides the additional freedom needed to compensate both the slope and curvature of the SH angular mismatch. The three-mode model explains this mechanism, and the full calculation identifies grating parameters for experimental tests. The next step is to fabricate the 2D structure, characterize its index modulation and nonlinear response, and measure the resulting SH enhancement.

\begin{acknowledgments}
K.S., D.G., and E.A. acknowledge support by the ArtPM project from the Research Council of Lithuania (LMTLT), agreement No. S-MIP-24-10. K.S. acknowledges support by the Spanish Ministry of Science, Innovation and Universities (MICINN) under project PID2022-138321NB-C21.
\end{acknowledgments}

\end{document}